\documentclass[aps,prb,reprint,superscriptaddress]{revtex4-2}
\usepackage{amsmath,amssymb,bm}
\usepackage{graphicx}
\usepackage{multirow,tabularx,array}
\usepackage[dvipsnames]{xcolor}
\usepackage[normalem]{ulem}
\usepackage{xurl}
\usepackage[colorlinks=true,urlcolor=blue,citecolor=blue,linkcolor=blue]{hyperref}
\graphicspath{{figs/}}
\begin{document}
	\preprint{APS/123-QED}
	
	\title{Ultrafast Magnetization switching in spherical magnetic nanoparticles under a chirped microwave pulse}
	
	\author{M. Mizanur Rahman}
	\affiliation{Physics Discipline, Khulna University, Khulna 9208, Bangladesh}
	
	\author{M. A. Jafar Pikul}
	\email{jafar.pikul@uri.edu}
	\affiliation{Department of Physics, University of Rhode Island, Kingston, RI 02881, USA}
	
	\author{Mohammad A. Jasem}
	\affiliation{Physics Discipline, Khulna University, Khulna 9208, Bangladesh}
	
	\author{M. A. S. Akanda}
	\affiliation{Department of Physics and Astronomy, University of Nebraska-Lincoln, Lincoln, NE 68503, USA}
	
	\author{M. T. Islam}
	\affiliation{Physics Discipline, Khulna University, Khulna 9208, Bangladesh}
	
	\begin{abstract}
    Fast and energy-efficient magnetization reversal has attracted significant attention in terms of both fundamental insights and applications in information technology. Here, we present a numerical study of ultrafast switching in a single-domain spherical nanoparticle driven by a circularly polarized cosine-chirped microwave pulse (CCMP), modeled using the Landau–Lifshitz–Gilbert (LLG) equation. The smooth spherical geometry suppresses edge-induced magnetic nonuniformities and supports coherent magnetization reversal. CCMP achieves reversal at a field amplitude of only 30 mT within 0.54 ns, whereas a constant-frequency microwave pulse of the same amplitude fails to induce switching. This enhanced switching efficiency arises from resonant energy exchange between the magnetization and the CCMP. The magnetization resonantly absorbs energy from CCMP before crossing the energy barrier and emits energy after crossing it. Furthermore, reliable switching persists at finite temperature. Notably, spherical nanoparticles require lower critical switching fields than cubic nanoparticles of comparable volume, and this difference becomes more substantial at larger volumes. These results suggest that CCMP may provide a promising route toward efficient nanoscale magnetic switching in spintronic applications.
    
	\end{abstract}
	
	\maketitle
	
	\section{Introduction}
	Magnetization reversal in single-domain magnetic nanoparticles has attracted
	considerable attention because of its potential applications in high-density
	data storage and information
	processing~\cite{Sun2000,Zitoun2002,Mahmoud2020,Hirohata2020}.
	As the dimensions of magnetic elements are reduced, thermal fluctuations
	increasingly destabilize the stored magnetic states and may induce
	spontaneous magnetization reversal~\cite{Woods2001}. Materials with large
	magnetic anisotropy are therefore desirable because they provide sufficiently
	high energy barriers for long-term thermal stability and low error
	rates~\cite{Mangin2006}. However, the same anisotropy barrier that stabilizes
	the magnetization also increases the field, current, or energy required to
	reverse it. Achieving rapid and reliable magnetization reversal with minimal
	energy consumption consequently remains a central challenge in the
	development of nanoscale magnetic memory devices. There are several approaches that have been proposed to study fast magnetization reversal in magnetic materials.
	Magnetization switching by a static magnetic field is conceptually simple, but generating sufficiently strong and spatially localized fields is technically challenging, especially in nanoscale devices~\cite{1998,Sun2005}.
	A constant frequency microwave pulses (CFMP) can assist reversal by resonantly
	exciting the magnetization precession~\cite{Bertotti2001,Sun2006,Zhu2010}. CFMP effectiveness,  however, depends strongly on the microwave frequency,
	amplitude, damping, and initial magnetic configuration, and relatively large
	field amplitudes or long excitation times may be
	required~\cite{Denisov2006,Okamoto2008,Tanaka2013}. Magnetization reversal
	can also be induced electrically through spin-transfer torque
	(STT)~\cite{Slonczewski1996,Berger1996,Tsoi1998,Katine2000,Stiles2002} or
	spin-orbit torque
	(SOT)~\cite{Manchon2008,MihaiMiron2010,Miron2011,Liu2012,Liu2025}. Although these mechanisms enable direct electrical control of nanomagnets, the high current densities required for switching can lead to substantial electrical dissipation and create challenges for device reliability~\cite{Koch2004,Taniguchi2008,Suzuki2009}. Microwave fields with time-dependent frequencies provide an alternative
	switching strategy in which the excitation frequency can be adjusted during
	reversal to follow the changing magnetization precession
	frequency~\cite{Thirion2003,Rivkin2006,Wang2009,Barros2011,Barros2013,Klughertz2014}.
	In Ref.~\cite{Thirion2003} demonstrated nonlinear resonance assisted switching
	of a single nanoparticle using a radio-frequency field together with a static
	bias field. Subsequent studies developed auto resonant and
	optimized microwave protocols to improve the efficiency of the reversal
	process~\cite{Barros2011,Barros2013,Klughertz2014}. A circularly polarized
	linear down-chirp microwave pulse was later shown to induce subnanosecond
	reversal of a single-domain nanoparticle where the applied microwave frequency decreases linearly~\cite{Islam2018}. The
	natural precession frequency of the magnetization, however, evolves
	nonlinearly as the magnetization moves across the anisotropy energy
	landscape~\cite{Cai2013}. The resulting frequency mismatch can reduce the
	efficiency of energy transfer during portions of the reversal trajectory. To improve the synchronization between the microwave field and the magnetization dynamics, a circularly polarized cosine-chirped microwave pulse (CCMP) was introduced, in which the instantaneous microwave frequency varies nonlinearly from \(+f_0\) to \(-f_0\), allowing it to more closely follow the evolving magnetization precession~\cite{IslamS2021}.
	This synchronization enables stimulated microwave energy
	absorption while the magnetization approaches the anisotropy barrier and
	stimulated energy emission after the barrier has been crossed. As a result,
	the microwave field can act successively as an energy source and an energy
	sink, thereby accelerating both barrier crossing and relaxation toward the
	reversed state. The efficiency of microwave driven reversal also depends on the geometry of
	the magnetic
	nanostructure~\cite{Ehrmann2019,Juthy2022,Li2021,Galvis2025}.
	Previous CCMP work focused primarily on cubic
	nanoparticles~\cite{IslamS2021}. Although cubic symmetry
	eliminates a preferred shape-anisotropy axis under uniform
	magnetization~\cite{Aharoni1998}, sharp edges and corners
	can generate nonuniform local demagnetizing fields.
	These fields may promote localized nucleation and pinning
	during magnetization reversal~\cite{Galvis2025}. A spherical nanoparticle lacks sharp edges and corners, which reduces these effects and favors a smoother, vortex-mediated reversal~\cite{Galvis2025, Adams2026}. The influence of this geometry on CCMP-driven switching,
	particularly on the required microwave amplitude, reversal time, phase
	synchronization, damping dependence, and finite-temperature behavior, has not
	yet been systematically established.
	
	In this work, we investigate CCMP-driven magnetization reversal in a single-domain spherical nanoparticle using
	micromagnetic simulations based on the LLG equation. We identify the microwave field amplitudes and chirp rates that enable successful switching and compare the resulting dynamics with those driven by a constant-frequency microwave pulse (CFMP). Our results show that CCMP reverses the magnetization within $0.54~\mathrm{ns}$ at a field amplitude of only $0.03~\mathrm{T}$, whereas a CFMP of the same amplitude fails to induce reversal. We compare the switching time with the theoretical minimum for field-driven reversal~\cite{Z.Z.Sun2006}. To understand the underlying mechanism, we examine the phase relation and energy exchange between the microwave field and the magnetization. We also investigate the influence of Gilbert damping on the reversal time, evaluate the switching behavior at $300~\mathrm{K}$, and compare the critical switching fields of spherical and cubic nanoparticles of comparable volume. These findings provide insight into the physical mechanism of CCMP-driven reversal and may guide the development of fast, low-field switching strategies for nanoscale magnetic devices.
	\section{Model and Methods}
	\begin{figure}
		\centering
		\includegraphics[width=1\linewidth]{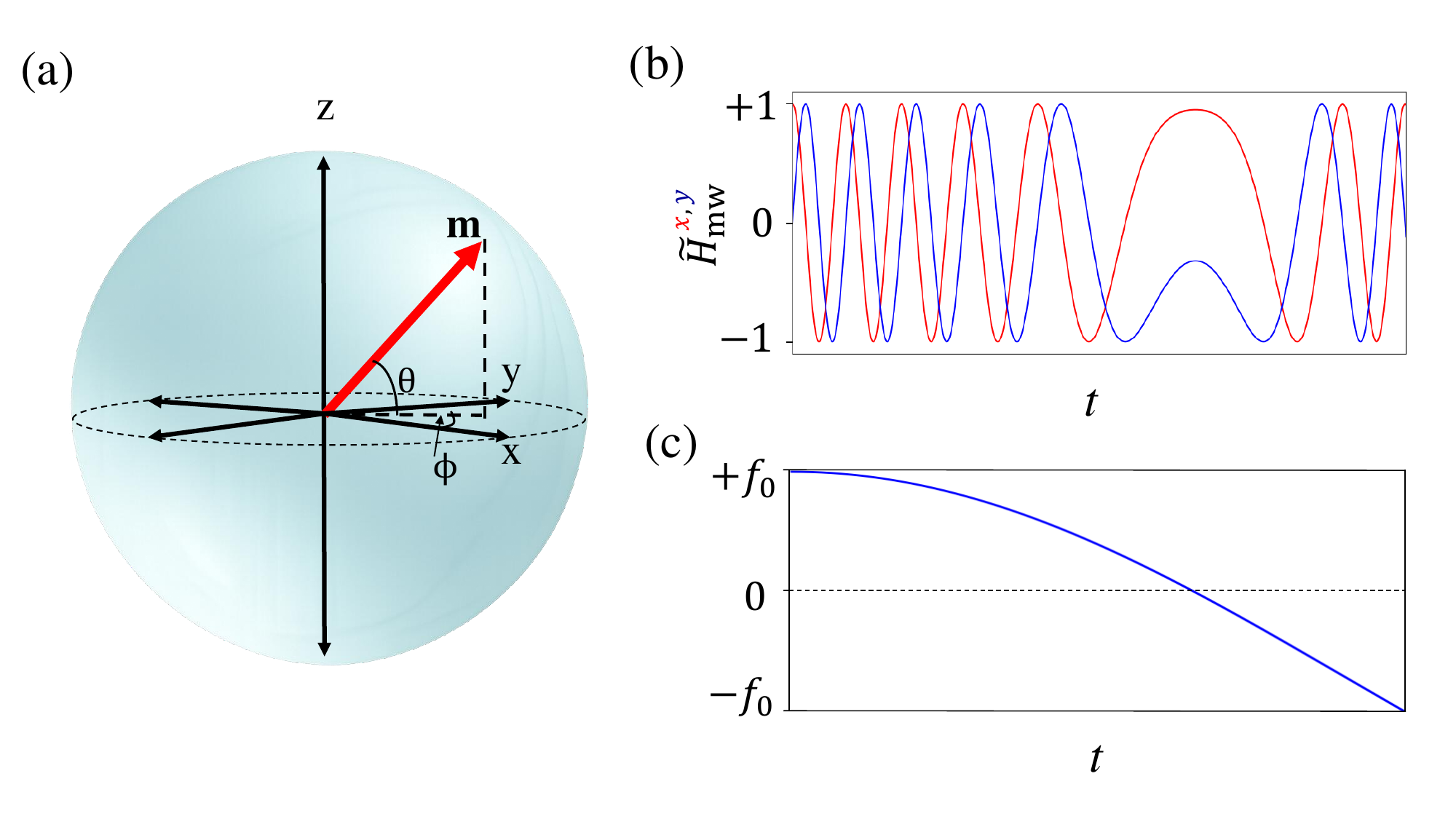}
		\caption{(a) Schematic of a magnetic nanoparticle modeled as a macrospin $\mathbf{m}$ (red arrow) with polar angle $\theta$ and azimuthal angle $\phi$. (b)  Temporal change of the orthogonal components of the normalized microwave field $\tilde{H}_\mathrm{mw}^{x,y}(t)$ along the $x$-axis (red line) and $y$-axis (blue line). (c) The frequency sweeping profile ($+f_0$ to $-f_0$) of CCMP across the pulse duration.}
		\label{fig:schematic}
	\end{figure}
	
	We consider a single-domain spherical nanoparticle with a uniaxial easy axis along the $+ \hat{z}$, as illustrated in FIG.~\ref{fig:schematic} (a). The nanoparticle dimensions are assumed to be significantly small so the magnetization \textbf{m} behaves as a single macrospin. We use a spherical nanoparticle where the equilibrium magnetization states are $\mathbf{m} = \pm \hat{z}$. In order to reverse \textbf{m}, the CCMP is applied, and the Landau–Lifshitz–Gilbert (LLG) equation governs the magnetization dynamics~\cite{Gilbert2004},
	\begin{equation}
		\frac{d\mathbf{m}}{dt}
		= -\gamma \mathbf{m} \times \mathbf{H}_{\mathrm{eff}}
		+ \alpha \, \mathbf{m} \times \frac{d\mathbf{m}}{dt}
		\label{eq:llg}
	\end{equation}
	where $\alpha$ is the Gilbert damping constant and $\gamma$ is the gyromagnetic ratio, $\mathbf{H}_{\mathrm{eff}}$ is the effective field consisting the microwave field $\mathbf{H}_{\mathrm{mw}}$ and the anisotropy field $\mathbf{H}_k = H_k m_z \hat{z}$. The resonance frequency of the nanoparticle can be obtained using the Kittel formula~\cite{kittel2004introduction}, $f_0= (\gamma H_k) /(2\pi)$; which is verified in FIG.~\ref{fig:ccmpvsconst} (c).
	For microwave field-driven magnetization reversal described by the LLG equation, the rate of energy change is expressed as~\cite{Sun2006},
	\begin{equation}
		\frac{dE}{dt} = -\alpha\gamma|\mathbf{m} \times \mathbf{H}_{\text{eff}}|^2 - \mathbf{m} \cdot \frac{d\mathbf{H}_{\text{mw}}}{dt}
		\label{energyrate}
	\end{equation}
	The first term of Eq.~\ref{energyrate} is always negative, ensuring energy dissipation due to $\alpha$, and the second term accounts for stimulated energy exchange between CCMP and \textbf{m}, which can be either positive (i.e., energy source) or negative (i.e., energy sink). The uniaxial anisotropy confines $\mathbf{m}$ to one of two stable states $\pm\hat{z}$,
	separated by an energy barrier. Reversal from $m_z = +1$ to $m_z = -1$ therefore requires
	$\mathbf{m}$ to overcome this barrier, during which the anisotropy field
	$\mathbf{H}_k$ weakens progressively and the resonant frequency
	$f_0 \propto m_z$ decreases to zero at the equator. After the barrier is crossed, $f_0$
	increases again as $\mathbf{m}$ descends toward $-\hat{z}$, with the precession sense
	reversed. Efficient reversal therefore demands that the microwave field remain phase synchronized
	with $\mathbf{m}$ throughout this process, so that $\mathbf{m}\cdot\dot{\mathbf{H}}_{\mathrm{mw}}$
	is maximized in the pre-equator regime and minimized thereafter. To satisfy this synchronization condition, we employ a CCMP following~\cite{IslamS2021},
	\begin{equation}
		\mathbf{H}_{\mathrm{mw}}(t)
		= H_{\mathrm{mw}}\bigl[\cos\phi(t)\,\hat{x} + \sin\phi(t)\,\hat{y}\bigr],
		\label{eq:ccmp}
	\end{equation}
	\noindent where $H_{\mathrm{mw}}$ is the field amplitude and $\phi(t) = 2\pi f_0\cos(2\pi R t)\,t$
	is the instantaneous phase, with $R$ (in units of GHz) denoting the chirp rate. The temporal
	evolution of the orthogonal components of the microwave
	field along the $x$- and $y$-axes is shown in FIG.~\ref{fig:schematic} (b),
	while the corresponding instantaneous frequency is shown in FIG.~\ref{fig:schematic} (c),
	\begin{equation}
		f(t) = \frac{1}{2\pi}\frac{d\phi}{dt}
		= f_0\bigl[\cos(2\pi Rt) - 2\pi Rt\,\sin(2\pi Rt)\bigr],
		\label{eq:frequency}
	\end{equation}
	The pulse duration $t_p$ is defined as the time
	required for frequency $f(t)$ to sweep from $+f_0$ to $-f_0$, is obtained from Eq.~\ref{eq:frequency} as $t_p = 1.307/2\pi R$. The rate of energy exchange between the CCMP and $\mathbf{m}$, corresponding to the second
	term in Eq.~\ref{energyrate}, then takes the explicit form; the detailed derivation is given in Sec. IV in the Supplemental Material~\cite{SM}
	\begin{equation}
		\begin{split}
			\dot{\varepsilon}
			= {} & -H_{\mathrm{mw}}\,2\pi f_0\,\sin\theta(t)\,\sin\Phi(t) \\
			& \times \left[\cos(2\pi Rt) - 2\pi Rt\,\sin(2\pi Rt)\right]
		\end{split}
		\label{eq:edot}
	\end{equation}
	where $\Phi(t)$ is the instantaneous angle between $\mathbf{m}$ and $\mathbf{H}_{\mathrm{mw}}$.
	The ultrafast and most efficient switching is achieved when $\Phi(t) \approx -90^\circ$,
	which constitutes the optimal switching condition under the CCMP. Throughout this work, the parameters of permalloy are chosen from typical experiments on microwave-driven magnetization reversal~\cite{Islam2018, IslamJ2021, Juthy2022, IslamS2021} as saturation
	magnetization $M_s = 10^{6}\,\mathrm{A\,m^{-1}}$, anisotropy field
	$H_k = 0.75\,\mathrm{T}$, corresponding to a uniaxial anisotropy
	constant $K_u = 3.75\times10^{5}\,\mathrm{J\,m^{-3}}$, gyromagnetic
	ratio $\gamma = 1.76\times10^{11}\,\mathrm{rad\,T^{-1}\,s^{-1}}$,
	Gilbert damping constant $\alpha = 0.02$, and exchange stiffness
	constant $A_{\mathrm{ex}} = 13\times10^{-12}\,\mathrm{J\,m^{-1}}$ (also see the TABLE S2 of the Supplemental Material~\cite{SM} for detailed material parameters). The spherical nanoparticle has a diameter of $D=20~\mathrm{nm}$ and is discretized into cubic computational cells of size $(2\times2\times2)~\mathrm{nm}^3$. We solved the LLG equation numerically using the MuMax3~\cite{Vansteenkiste2014} package for a time-dependent circularly polarized microwave field. We consider a switching time window of $1~\mathrm{ns}$ at $0~\mathrm{K}$ temperature, with a minimum switching criterion of $m_z=-0.9$.
	\section{Numerical Results}
	\begin{figure}
		\centering
		\includegraphics[width=1\linewidth]{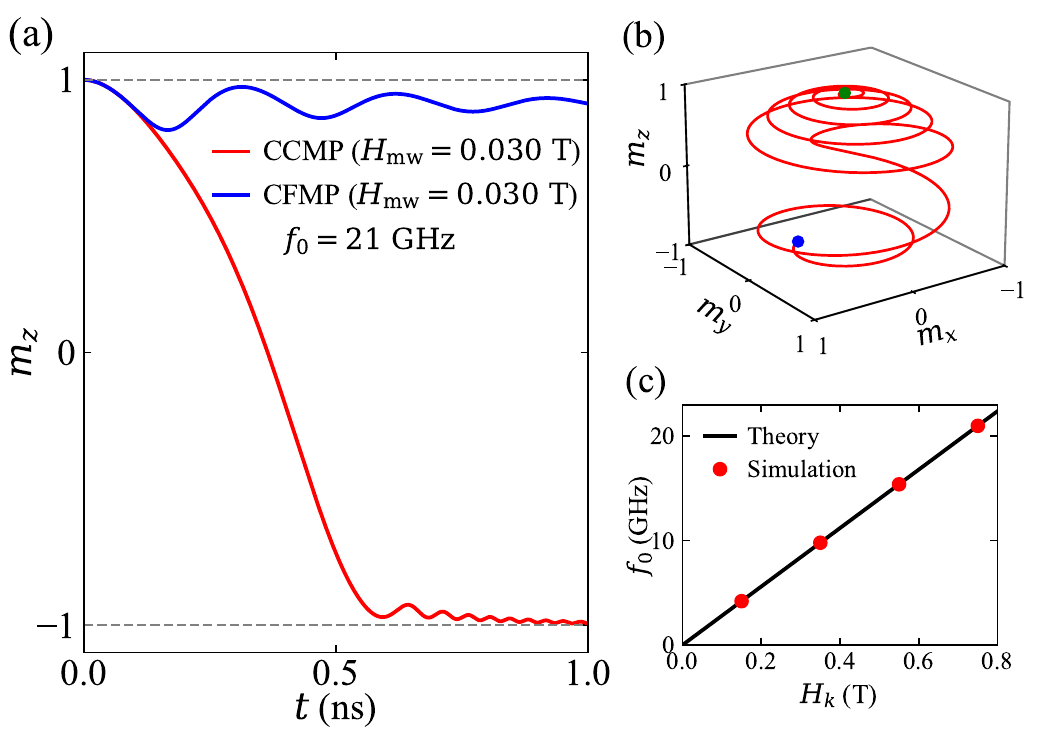}
		\caption{(a) Time evolution of $m_z$ under different driving sources: the red line corresponds to a cosine-chirp microwave pulse (CCMP) with $f_0 = 21\,\text{GHz}$, $H_{\mathrm{mw}} = 0.03\,\text{T}$, and $R = 0.379\,\text{ns}^{-1}$, while the blue line represents a constant frequency microwave pulse (CFMP) with $f_0 = 21\,\text{GHz}$, $H_{\mathrm{mw}} = 0.03$~T (b) A complete corresponding switching trajectory under CCMP from $m_z = +1$ to $m_z = -0.9$. (c) Resonance frequency $f_{0}$ as a function of the anisotropy field $H_{k}$ from simulation (red dots) and theory (black line).}
		\label{fig:ccmpvsconst}
	\end{figure}
	We first investigate CCMP-driven magnetization reversal in a
	spherical nanoparticle. At $t=0$, the magnetization is aligned
	along the easy axis ($m_z=+1$), with a resonance frequency of
	$21~\mathrm{GHz}$, which we choose as the initial microwave
	frequency $f_0$. In order to identify the most efficient reversal scheme, we systematically scan the microwave field amplitude $H_{\mathrm{mw}}$ and the chirp rate $R$ to determine their minimal and optimal values, respectively. This results reveals that ultra-fast switching can be achieved with $H_{\mathrm{mw}} = 0.03~\mathrm{T}$, $f_0 = 21~\mathrm{GHz}$, and $R = 0.379~\mathrm{ns}^{-1}$, as shown by the red line in FIG.~\ref{fig:ccmpvsconst} (a). The corresponding magnetization dynamics are shown in the supplementary video (Movie\_S1.mp4 in the Sec. IV of Supplemental Material~\cite{SM}), where complete magnetization reversal occurs within \(0.54~\mathrm{ns}\). For comparison, we applied CFMP with $H_\text{mw} = 0.03~\mathrm{T}$. Under CFMP excitation, however, $\mathbf{m}$ fails to switch and instead merely precesses about its initial orientation; complete reversal of $\mathbf{m}$ requires a CFMP amplitude approximately 16.67 times larger than CCMP ($H_\text{mw} \approx 0.50~\mathrm{T}$).  This contrast clearly demonstrates that CCMP achieves magnetization reversal far more energy-efficiently than CFMP, a feature that is particularly desirable for practical device applications. The magnetization trajectory under CCMP, shown in FIG.~\ref{fig:ccmpvsconst} (b), further confirms that the reversal proceeds rapidly. FIG~\ref{fig:ccmpvsconst} (c) shows the resonance frequency $f_0$ as a function of the anisotropy field $H_k$. The simulation results closely agree with the theoretical prediction, confirming the expected linear dependence of $f_0$ on $H_k$.
	
\begin{figure}[ht]
		\centering
		\includegraphics[width=1\linewidth]{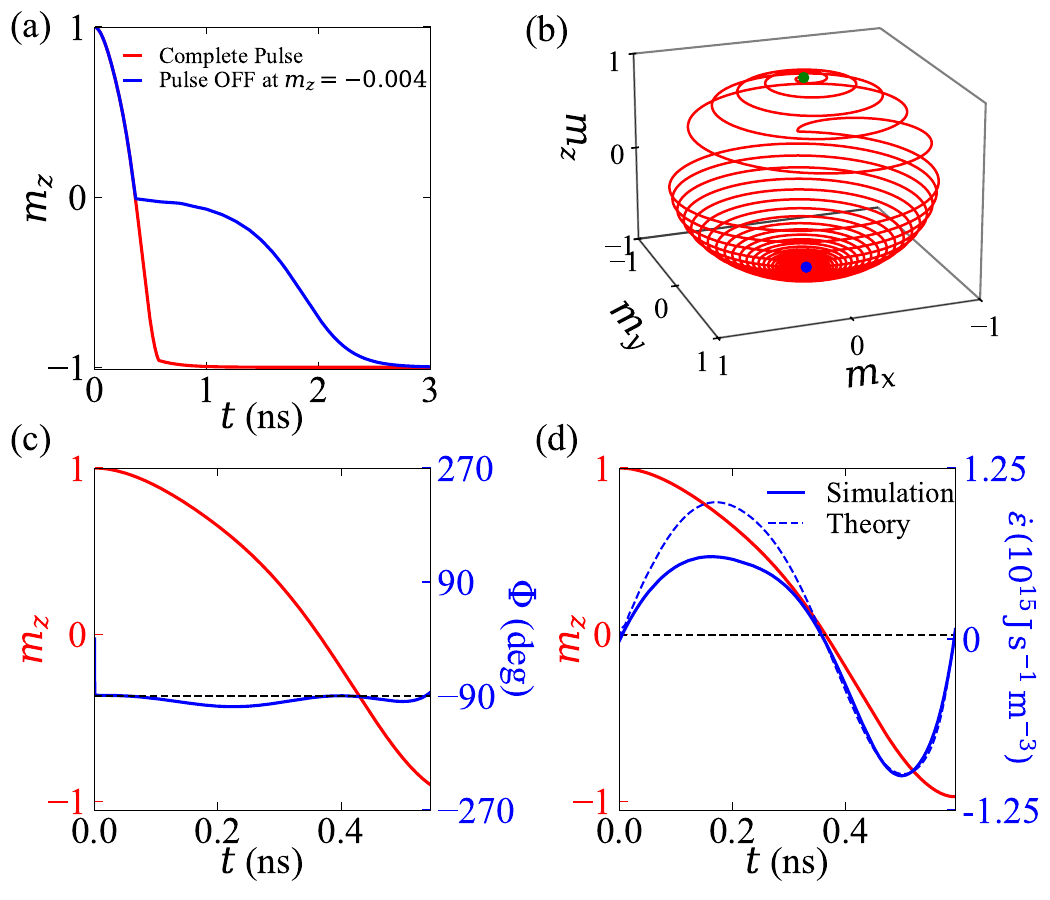}
		\caption{(a) Magnetization reversal driven by the CCMP characterized by $f_0 = 21~\mathrm{GHz}$, $H_{\mathrm{mw}} = 0.03~\mathrm{T}$, and $R = 0.379~\mathrm{ns}^{-1}$. The red line represents the complete pulse-driven switching process, while the blue line shows the case where the microwave field is switched off at $m_z = -0.004$. (b) Magnetization trajectory after the microwave field is turned off when $m_z = -0.004$. (c) Time evolution of the magnetization component $m_z$ (red line) and the corresponding relative angle $\Phi$ (blue line). (d) Time evolution of $m_z$ (red line) and the corresponding energy change rate $\dot{\varepsilon}$ of the magnetization (blue line), and the blue dashed line represents the theoretical fit.}
		\label{fig:pulseonoff}
	\end{figure}

	To gain more physical insight into the fast switching by the CCMP, we investigate the magnetization dynamics more closely. The red line in FIG.~\ref{fig:pulseonoff}(a) shows the magnetization reversal driven by the CCMP with $f_0 = 21$~GHz, $H_{mw} = 0.03$~T and $R = 0.379$~ns$^{-1}$.
	We turn off the field at $m_z = -0.004$, just as $\mathbf{m}$ crosses the equator.
	The magnetization goes rapidly from $m_z = +1$ to $m_z = -0.004$, but after the equator, the reversal is significantly slower ($\approx 3$~ns), as shown by the blue line in FIG.~\ref{fig:pulseonoff}(a).
	The corresponding trajectories in FIGs.~\ref{fig:ccmpvsconst}(b) and \ref{fig:pulseonoff}(b) depict this difference.
	In both cases, $\mathbf{m}$ rotates counterclockwise before crossing the equator and clockwise afterward.
	When the CCMP is turned off just after $\mathbf{m}$ crosses the energy barrier [FIG.~\ref{fig:pulseonoff}(b)], however, $\mathbf{m}$ completes many turns after the crossing because it relaxes only through Gilbert damping, whereas under the full CCMP [FIG.~\ref{fig:ccmpvsconst}(b)] it reaches the reversed state shortly after the crossing. The CCMP therefore accelerates not only the climb to the energy barrier but also the descent from it.
	
	To identify the mechanism, we analyze the phase difference $\Phi(t) = \phi_m(t) - \phi(t)$, where $\phi_m(t)$ and $\phi(t)$ are the azimuthal angles of the in-plane component of $\mathbf{m}$ and of the microwave field, respectively, together with the energy change rate $\dot{\varepsilon}(t)$.
	FIGs~\ref{fig:pulseonoff}(c) and \ref{fig:pulseonoff}(d) show $\Phi(t)$ and $\dot{\varepsilon}(t)$ (blue lines), respectively, alongside $m_z(t)$ (red lines) for the complete reversal.
	From $t = 0$ to $0.35$~ns, as $\mathbf{m}$ moves from $m_z = +1$ to the equator, $\Phi(t)$ stays close to $-90^\circ$ with only small oscillations, while $\dot{\varepsilon}(t)$ is positive and varies smoothly.
	The CCMP thus acts as an energy source, and $\mathbf{m}$ crosses the energy barrier through stimulated energy absorption.
	From $t = 0.35$ to $0.54$~ns, as $\mathbf{m}$ proceeds to $m_z = -1$, $\Phi(t)$ remains at about $-90^\circ$ but $\dot{\varepsilon}(t)$ becomes negative.
	The CCMP now acts as an energy sink, removing energy from $\mathbf{m}$ through stimulated emission.
	Because $\Phi(t)$ is nearly the same on both sides of the equator, this sign change originates from the instantaneous frequency of the CCMP, which passes through zero and reverses the rotation of the microwave field as the precession of $\mathbf{m}$ itself changes sense.
	The nearly constant $\Phi(t)$ shows that the microwave field remains synchronized with the magnetization precession throughout the reversal.
	
	To verify Eq.~(\ref{eq:edot}), we compare the simulated and theoretical $\dot{\varepsilon}(t)$, shown by the solid and dashed blue lines in Fig.~\ref{fig:pulseonoff}(d), respectively.
	The CCMP exchanges energy with $\mathbf{m}$ most efficiently when it is perpendicular to the in-plane component of $\mathbf{m}$, i.e., at $\Phi = -90^\circ$, where both energy absorption and emission are maximal~\cite{Islam2018,IslamS2021}.
	Throughout the reversal, $\Phi$ remains close to this optimal value [Fig.~\ref{fig:pulseonoff}(c)], and the theory accordingly captures the simulated $\dot{\varepsilon}$, with only a slight overestimate in the first half ($m_z$ from $1$ to $0$), where $\Phi$ deviates slightly from $-90^\circ$.
	Because this phase relation maintains the frequency matching between the microwave field and the magnetization precession, CCMP-driven switching is more energy efficient than conventional schemes, as discussed earlier.
	These results show that the CCMP drives stimulated microwave absorption before the magnetization crosses the energy barrier and stimulated emission after it.
	\begin{figure*}
		\centering
		\includegraphics[width=1\textwidth]{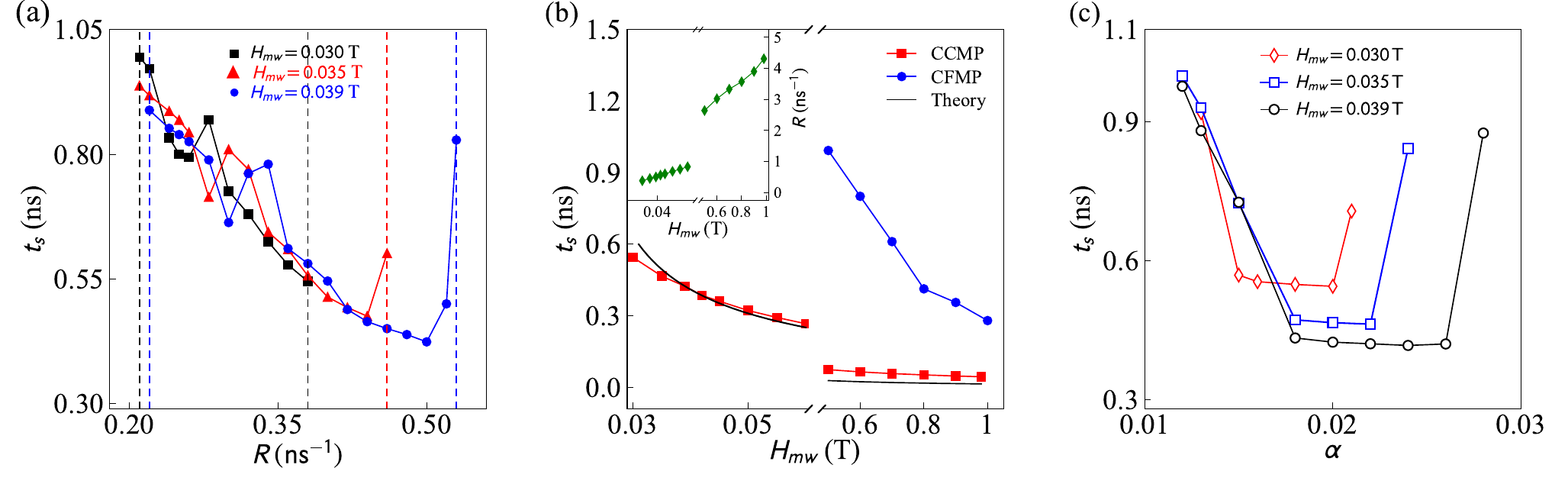}
		\caption{We keep the frequency $f_0=21~\mathrm{GHz}$ (a) Magnetization reversal switching time $t_s$ as a function of chirp rate $R$ for microwave field amplitudes $H_{\mathrm{mw}}$ of 0.030 T, 0.035 T, and 0.039 T. The vertical dashed lines mark the critical magnetization-switching upper and lower window, where the minimum criterion is $m_z=-0.9$. (b) Magnetization reversal times for different switching strategies are compared as a function of field amplitude. The black line indicates the theoretical limit~\cite{Z.Z.Sun2006}, while red squares and blue circles represent CCMP and CFMP, respectively. Inset: optimal chirp rate $R$ as a function of $H_{\mathrm{mw}}$ for all CCMP-driven magnetization reversal. (c) Gilbert damping range $\alpha$ for successful magnetization reversal at different $H_{\mathrm{mw}}$, using the optimal chirp rate $R = 0.379~\mathrm{ns}^{-1}$.}
		\label{fig:switching}
	\end{figure*}
	
	Building on this physical picture of energy absorption and emission across the equator, we now examine how the switching time depends on the chirp rate $R$ and microwave field amplitude $H_{\mathrm{mw}}$. FIG.~\ref{fig:switching} (a) shows the critical switching time $t_s$ window for different chirp rates $R$, where each line corresponds to a distinct microwave field amplitude $H_{\mathrm{mw}}$. For every amplitude, a finite switching window is observed in which magnetization reversal takes place successfully. At low chirp rates, the switching time is considerably large. However, it gradually decreases with increasing chirp rate, and near the end of the switching window, switching time increases again because of a mismatch between complex magnetization dynamics and the applied CCMP. Furthermore, in the central region of the window, the switching time exhibits small dependence on both the chirp rate $R$ and the microwave field amplitude $H_{\mathrm{mw}}$ because of highly nonlinear magnetization reversal. This indicates a high degree of flexibility in selecting the chirp rate $R$ and microwave field amplitude $H_{\mathrm{mw}}$. 
	
	With $R = 0.379 \, \text{ns}^{-1}$ and $H_{\mathrm{mw}} = 0.03\,\mathrm{T}$, a wide range of initial frequencies from $20.2~\mathrm{GHz}$ to $21~\mathrm{GHz}$ can be chosen, for which the reversal time varies between $0.54~\mathrm{ns}$ and $1~\mathrm{ns}$. To better evaluate the effectiveness of our strategy, we investigate the optimal reversal time using CCMP of frequency $f_0=21~\mathrm{GHz}$ and $H_{\mathrm{mw}} = 0.03\text{-}0.98~\mathrm{T}$ (red squares) and then compare it with the theoretical limit~\cite{Z.Z.Sun2006} of the same field amplitude (black line), shown in FIG.~\ref{fig:switching} (b). The inset graph presents the corresponding rates for the fastest reversal. To demonstrate that magnetization reversal can be achieved using a small field with CCMP, we compare it with CFMP (blue line in FIG.~\ref{fig:switching} (b)). We find that CFMP fails to induce reversal when the amplitude is below 0.5 T, whereas CCMP still enables successful switching and is almost similar to the theoretical limit.
	
	The Gilbert damping parameter $\alpha$ also plays a crucial role in the magnetization dynamics and consequently affects the reversal process and switching time~\cite{Wang2010, zhao2024thickness}. During CCMP-induced magnetization reversal, efficient magnetization reversal requires weak damping during the energy absorption stage and stronger damping during the subsequent relaxation toward the stable state. FIG.~\ref{fig:switching} (c) shows the dependence of switching time $t_s$ on the damping $\alpha$ for three different microwave field amplitudes $H_{\mathrm{mw}}$, where the optimal chirp rate $R = 0.379~\mathrm{ns}^{-1}$ is used for each field. At low damping values, all three lines exhibit relatively large switching times, as insufficient damping limits the energy dissipation required for the magnetization to settle into the reversed state efficiently. With increasing $\alpha$ in an intermediate range, the switching time decreases rapidly and saturates at a minimum plateau, indicating optimal damping for fast switching. Beyond this optimal range, at higher damping values, the switching time increases sharply for all field amplitudes, showing that large damping reduces the precessional motion required for switching. Therefore, it is important to determine the optimal value of $\alpha$.
	
\begin{figure}
		\centering
		\includegraphics[width=1\linewidth]{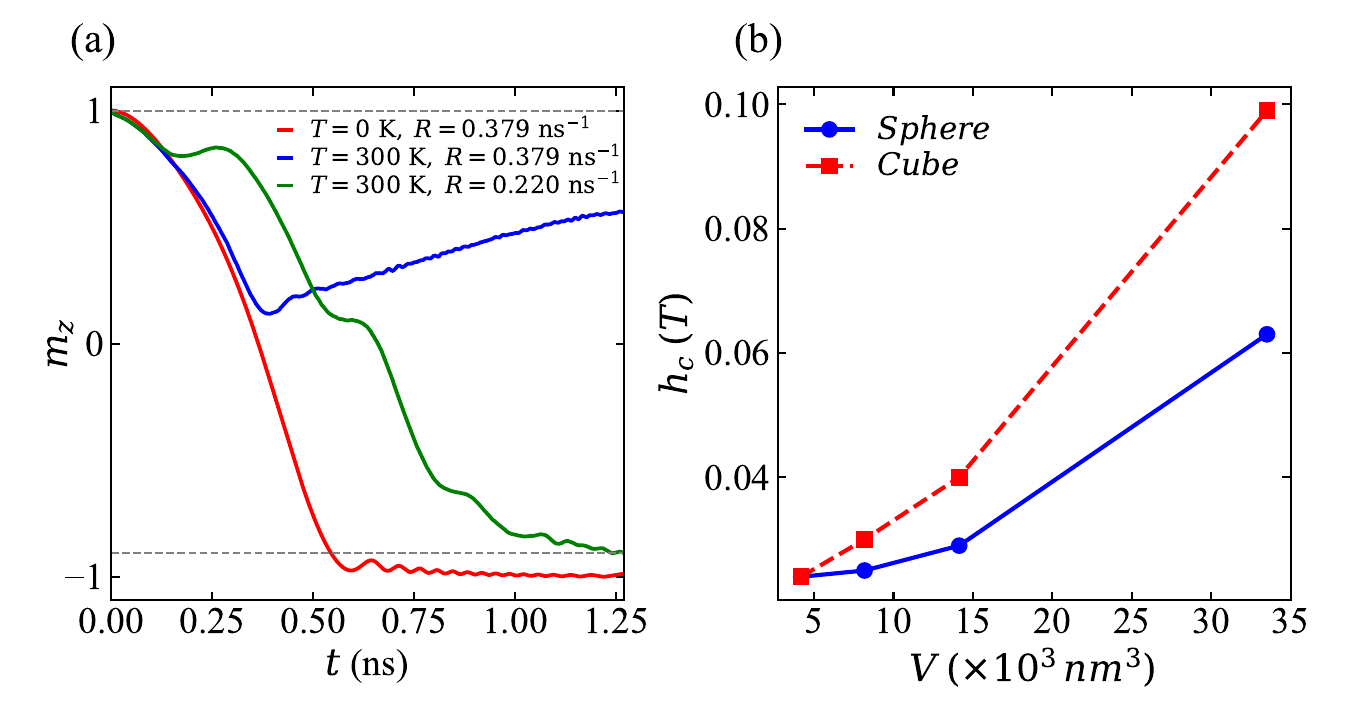}
		\caption{(a) Time evolution of the normalized magnetization $m_z$ under finite temperatures (0 $K$ and 300 $K$) and chirp rates $R$. The red line corresponds to $T = 0~\mathrm{K}$ and $R = 0.379~\mathrm{ns^{-1}}$, the blue line to $T = 300~\mathrm{K}$ and $R = 0.379~\mathrm{ns^{-1}}$, and the green line to $T = 300~\mathrm{K}$ and $R = 0.220~\mathrm{ns^{-1}}$. The blue and green lines show the ensemble-averaged results from 15 simulations with independent random thermal seeds. At 300~$K$, magnetization switching does not occur for $R = 0.379~\mathrm{ns^{-1}}$; however, reducing the chirp rate to $R = 0.220~\mathrm{ns^{-1}}$ results in successful magnetization reversal, where we consider the minimum switching criterion of $ m_z=-0.8$. (b) Critical switching field amplitude ($h_c$) as a function of particle volume ($V$) for spherical and cubic geometries.}
		\label{fig:timeevolution}
	\end{figure}

	Finally, we investigate the performance of the proposed CCMP strategy at finite temperature. FIG~\ref{fig:timeevolution} (a) presents the magnetization dynamics for three cases. At $0~\mathrm{K}$, the CCMP successfully achieves magnetization reversal for a microwave field amplitude of $H_{\mathrm{mw}} = 0.03~\mathrm{T}$ and a chirp rate of $R = 0.379~\mathrm{ns^{-1}}$, using the same parameters as in FIG.~\ref{fig:ccmpvsconst} (a), as indicated by the red line.
	When the temperature is increased to $300~\mathrm{K}$, while keeping the microwave field amplitude and chirp rate unchanged, complete magnetization reversal is no longer achieved, as thermal fluctuations disrupt the deterministic switching process. This behavior is illustrated by the blue curve and further demonstrated in the supplementary video (Movie\_S2.mp4 in the Sec. III of Supplemental Material~\cite{SM}) which is generated using PyVista~\cite{PyVista}. To compensate for thermal effects, the chirp rate is optimized to $R = 0.220~\mathrm{ns}^{-1}$ at $300~\mathrm{K}$. The blue and green curves represent the ensemble-averaged magnetization obtained from 15 simulations using different random thermal seeds. The optimized chirp rate enables successful magnetization reversal, as shown by the green curve and further illustrated in the supplementary video (Movie\_S3.mp4 in the Sec. III of Supplemental Material~\cite{SM}). These results demonstrate that, although thermal fluctuations hinder the switching process under the optimized zero-temperature parameters, reliable magnetization reversal can still be achieved at room temperature by appropriately tuning the chirp rate. This finding highlights the robustness of the proposed CCMP strategy and suggests its potential applicability in practical magnetic nanodevices operating under ambient conditions.
	
	FIG~\ref{fig:timeevolution}(b) illustrates the variation of the critical switching field ($h_c$) with particle volume ($V$) for spherical and cubic geometries. For both geometries, $h_c$ increases with increasing particle volume, indicating that larger particles require stronger microwave excitation to achieve magnetization reversal. Notably, spherical nanoparticles generally exhibit lower critical switching fields than cubic nanoparticles, with the difference becoming more pronounced at larger volumes. At the smallest volume, however, both geometries exhibit nearly identical switching fields. These results suggest that particle geometry plays an important role in determining switching efficiency, potentially owing to differences in their demagnetizing fields and the influence of sharp edges and corners in cubic particles.
	
	\section{Conclusion}
	In summary, we investigated the ultrafast magnetization reversal of a single-domain spherical nanoparticle driven by a circularly polarized CCMP, using micromagnetic simulations based on the LLG equation. The spherical geometry was chosen over the cubic because its smooth and continuous surface eliminates geometric singularities at corners and edges, which are known to introduce stray field divergence and preferential nucleation sites that obscure the intrinsic switching mechanism. The CCMP reverses the magnetization
	within $0.54~\mathrm{ns}$ using a small field amplitude of
	$H_{\mathrm{mw}} = 0.03~\mathrm{T}$, $f_0 = 21~\mathrm{GHz}$, and
	$R = 0.379~\mathrm{ns^{-1}}$. The CCMP switching times remain close to the
	theoretical minimum for field-driven reversal over the entire amplitude range 
	studied.
	
	The efficiency of the CCMP originates from phase synchronization between
	the microwave field and the magnetization where the nonlinearly swept frequency
	closely follows the instantaneous precession frequency, keeping the relative
	angle $\Phi$ near $-90^{\circ}$ throughout the reversal. As a result, the
	pulse supplies energy to the magnetization before it crosses the anisotropy
	barrier and extracts energy after the crossing, acting successively as an
	energy source and an energy sink and thereby significantly shortening the
	switching time. Successful reversal is obtained over wide windows of chirp
	rate, field amplitude, and initial frequency, and the switching time in the
	central region of these windows is only weakly sensitive to the driving
	parameters, offering considerable flexibility for practical implementation.
	The switching time also depends nonmonotonically on the Gilbert damping
	constant where an intermediate damping range yields the fastest reversal, while
	both weaker and stronger damping slow the process. Finally, although thermal
	fluctuations at $300~\mathrm{K}$ prevent switching under the optimized
	zero-temperature parameters, reliable reversal is recovered by reducing the
	chirp rate to $R = 0.220~\mathrm{ns^{-1}}$, demonstrating the thermal
	robustness of the protocol. Recent studies~\cite{IslamJ2021,Chowdhury2023}
	further suggest that thermal agitation can lower the required driving
	parameters, so the CCMP parameters might be reduced further at elevated
	temperatures. Moreover, our analysis indicates that spherical nanoparticles require lower switching field than cubic nanoparicles of comparable volume. This highlights the importance of particle geometry in determining switching efficiency. These findings indicate that CCMP-driven reversal of spherical nanoparticles is a promising route toward ultrafast, energy-efficient, and thermally robust magnetic memory devices.

	\section*{Acknowledgments}
	We thank the Institute for Theoretical and Computational Physics Research (ITCPR), Bangladesh, for providing the platform and resources for this study.
	
	\section*{Data availability}
	The data and analysis code that support the findings of this study are available from the corresponding author upon reasonable request.

\end{document}


\title{Supplementary Material for:\\Ultrafast Magnetization switching in spherical magnetic nanoparticles under a chirped microwave pulse}

\author{M. Mizanur Rahman}
\affiliation{Physics Discipline, Khulna University, Khulna 9208, Bangladesh}

\author{M. A. Jafar Pikul}
\email{jafar.pikul@uri.edu}
\affiliation{Department of Physics, University of Rhode Island, Kingston, RI 02881, USA}

\author{Mohammad A. Jasem}
\affiliation{Physics Discipline, Khulna University, Khulna 9208, Bangladesh}

\author{M. A. S. Akanda}
\affiliation{Department of Physics and Astronomy, University of Nebraska-Lincoln, Lincoln, NE 68503, USA}

\author{M. T. Islam}
\affiliation{Physics Discipline, Khulna University, Khulna 9208, Bangladesh}
\date{\today}

\begin{abstract}
This supplementary material contains: (i) a description of the micromagnetic simulations used to
produce the supplementary movies, (ii) FIG. \ref{fig:snapshots} showing the still frames from the movies. (iii) a derivation of the rate of change of the magnetic energy under a circularly polarized cosine-chirped microwave pulse (CCMP), (iv) captions for
\movie{1}--\movie{3}, which show the three-dimensional magnetization dynamics
of a \SI{20}{nm} single-domain nanosphere driven by the CCMP field at
$T=0$ and $T=\SI{300}{K}$.
\end{abstract}

\maketitle

\section{List of supplementary files}

\begin{table}[h]
\caption{Files provided as supplementary material. All movies are MP4
(H.264, YUV 4:2:0, $1200\times1080$ pixels, \SI{25}{fps}, no audio,
\SI{10.04}{s}, 251 frames).}
\label{tab:files}
\begin{ruledtabular}
\begin{tabular}{lll}
File & Content & Simulation \\
\hline
\texttt{SI.pdf} & This document & -- \\
\texttt{Movie\_S1.mp4} & 3D magnetization dynamics & $T=\SI{0}{K}$, $R=\SI{0.379}{GHz}$ \\
\texttt{Movie\_S2.mp4} & 3D magnetization dynamics & $T=\SI{300}{K}$, $R=\SI{0.379}{GHz}$ \\
\texttt{Movie\_S3.mp4} & 3D magnetization dynamics & $T=\SI{300}{K}$, $R=\SI{0.220}{GHz}$ \\
\end{tabular}
\end{ruledtabular}
\end{table}

\section{Simulation details}
\label{sec:model}

All simulations were performed with the GPU-accelerated micromagnetic simulation package MuMax3 (version 3.10)~\cite{Vansteenkiste2014}, which integrates the Landau--Lifshitz--Gilbert (LLG) equation [Eq.~\eqref{eq:llg} of the main text] with the effective field containing exchange, demagnetizing, uniaxial anisotropy and CCMP field contributions [Eq.~\eqref{eq:ccmp} of the main text]
and, for $T>0$, a stochastic thermal field. Finite-temperature simulations
use the adaptive time-stepping scheme for the stochastic LLG equation
implemented in MuMax3~\cite{Leliaert2017}. This section lists only the
numerical details needed to reproduce the movies.

\paragraph{Geometry.}
The simulation box is $\SI{80}{nm}\times\SI{80}{nm}\times\SI{80}{nm}$,
discretized into $40\times40\times40$ cubic cells of edge
$\SI{2}{nm}$. The magnetic body is a sphere of diameter $D=\SI{20}{nm}$
at the centre of the box (MuMax3 \texttt{ellipsoid} geometry), comprising
552 magnetic cells. The cell size is below the exchange length
$\ell_{\mathrm{ex}}=\sqrt{2A_{\mathrm{ex}}/(\mu_0 M_{\mathrm s}^2)}\approx\SI{4.5}{nm}$.

\paragraph{Material parameters.}
The parameters are listed in TABLE~\ref{tab:params}.
The system represents a Permalloy-inspired uniaxial
ferromagnetic model, with an exchange stiffness
comparable to that commonly used for Permalloy.
The saturation magnetization and uniaxial anisotropy
are chosen phenomenologically to investigate
microwave-driven magnetization dynamics in a
spherical nanoparticle. The easy axis is along
$\hat{\mathbf z}$ and the initial state is uniform,
$\mathbf m=+\hat{\mathbf z}$.
For a sphere the demagnetizing tensor is isotropic,
so the anisotropy field
$\mu_0 H_K=2K_u/M_{\mathrm s}=\SI{0.75}{T}$
alone sets the small-angle ferromagnetic resonance
frequency
$f_{\mathrm{FMR}}=\gamma H_K/2\pi
\approx\SI{21.0}{GHz}$, which equals the initial
microwave frequency $f_0$
(Table~\ref{tab:params}).

\begin{table}[h]
\caption{Simulation parameters (identical in all runs unless stated).}
\label{tab:params}
\begin{ruledtabular}
\begin{tabular}{lll}
Quantity & Symbol & Value \\
\hline
Saturation magnetization & $M_{\mathrm s}$ & \SI{e6}{A/m} \\
Exchange stiffness & $A_{\mathrm{ex}}$ & \SI{13e-12}{J/m} \\
Uniaxial anisotropy constant & $K_{u}$ & \SI{3.75e5}{J/m^3} \\
Easy axis & $\hat{\mathbf u}$ & $(0,0,1)$ \\
Gilbert damping & $\alpha$ & 0.02 \\
Sphere diameter & $D$ & \SI{20}{nm} \\
Cell size & & $\SI{2}{nm}\times\SI{2}{nm}\times\SI{2}{nm}$ \\
Grid & & $40\times40\times40$ \\
Temperature & $T$ & \SI{0}{K} (\movie{1}), \SI{300}{K} (\movie{2}, \movie{3}) \\
CCMP amplitude & $H_{\mathrm{mw}}$ & \SI{30}{mT} \\
Initial CCMP frequency & $f_0$ & \SI{21}{GHz} \\
Chirp rate parameter & $R$ & \SI{0.379}{GHz} (\movie{1}, \movie{2}), \SI{0.220}{GHz} (\movie{3}) \\
Simulated time & & \SI{1}{ns} \\
Magnetization snapshot interval & & \SI{1}{ps} (1001 snapshots) \\
Averaged-quantity output interval & & \SI{0.1}{ps} \\
\end{tabular}
\end{ruledtabular}
\end{table}

\paragraph{Stochastic LLG equation.}
For $T>0$ the magnetization dynamics is governed by the stochastic
Landau--Lifshitz--Gilbert (sLLG) equation~\cite{Brown1963,Islam2021}
\begin{equation}
  \frac{d\mathbf{m}_i}{dt}
  = -\gamma\,\mathbf{m}_i\times\left(\mathbf{H}_{\mathrm{eff},i}
    +\mathbf{h}_{\mathrm{th},i}\right)
  + \alpha\,\mathbf{m}_i\times\frac{d\mathbf{m}_i}{dt},
  \label{eq:sLLG}
\end{equation}
where $\mathbf m_i$ is the unit magnetization of cell $i$, $\gamma$ and
$\alpha$ are the gyromagnetic ratio and Gilbert damping constant (same
convention as Sec.~\ref{sec:energy}), $\mathbf H_{\mathrm{eff},i}$ is the
deterministic effective field, and $\mathbf h_{\mathrm{th},i}$ is a
stochastic thermal field that represents the coupling of the magnetizations to at temperature $T$.
Equation ~\eqref{eq:sLLG} reduces to the deterministic LLG equation (Equation \eqref{eq:llg}) for
$T=0$. The thermal field is modelled as Gaussian white noise, uncorrelated
between cells and between Cartesian components~\cite{Brown1963,Islam2021},
\begin{align}
  \left\langle h_{\mathrm{th},ip}(t)\right\rangle &= 0, \nonumber\\
  \left\langle h_{\mathrm{th},ip}(t)\,h_{\mathrm{th},jq}(t+\Delta t)\right\rangle
  &= \frac{2\alpha k_{\mathrm B}T}{\mu_0\gamma M_{\mathrm s}V}\,
     \delta_{ij}\,\delta_{pq}\,\delta(\Delta t),
  \label{eq:thermal}
\end{align}
where $\langle\cdots\rangle$ is the ensemble average, $i,j$ label the
micromagnetic cells, $p,q\in\{x,y,z\}$ the Cartesian components,
$k_{\mathrm B}$ is the Boltzmann constant and $V$ the volume of one cell.

In MuMax3 the delta-correlated field is
discretized over each time step $\Delta t$ as
\begin{equation}
  \mathbf B_{\mathrm{th},i} = \mu_0\mathbf h_{\mathrm{th},i}
  = \boldsymbol\eta_i(t)\,
  \sqrt{\frac{2\alpha k_{\mathrm B}T}{M_{\mathrm s}\gamma_{\mathrm{LL}}V\Delta t}},
  \label{eq:Bth}
\end{equation}
where $\boldsymbol\eta_i$ is a vector of independent standard normal
random numbers, regenerated for every cell and every time step,
$\gamma_{\mathrm{LL}}=\SI{1.7595e11}{rad\,T^{-1}s^{-1}}$, and
$V=(\SI{2}{nm})^3=\SI{8}{nm^3}$. The $1/\sqrt{\Delta t}$ scaling of $\mathbf B_{\mathrm{th}}$ makes the
time-integrated noise, and hence the simulated dynamics, independent of
the time step. Equation~\eqref{eq:sLLG} is
integrated with the adaptive Heun scheme (Stratonovich interpretation),
with the random seed listed in Table~\ref{tab:params}.

\paragraph{Visualization.}
Magnetization snapshots (OVF~2.0 files) were rendered with
PyVista~\cite{Sullivan2019}. Each arrow is a cell-centred glyph oriented
along the local $\mathbf m$ and coloured by $m_z$ using a diverging
red--white--blue colour map with fixed limits $m_z\in[-1,1]$
(red: $m_z=-1$; blue: $m_z=+1$). Only cells inside the sphere are drawn,
and the camera and colour scale are fixed for the whole movie. Every fourth
snapshot was used, so consecutive video frames are \SI{4}{ps} apart and
\SI{1}{s} of video corresponds to \SI{100}{ps} of simulated time. The
simulated time is shown in the upper-left corner of each frame, and a
Cartesian axis triad is shown in the lower-right corner.

\begin{figure}[H]
\centering
\includegraphics[width=\linewidth]{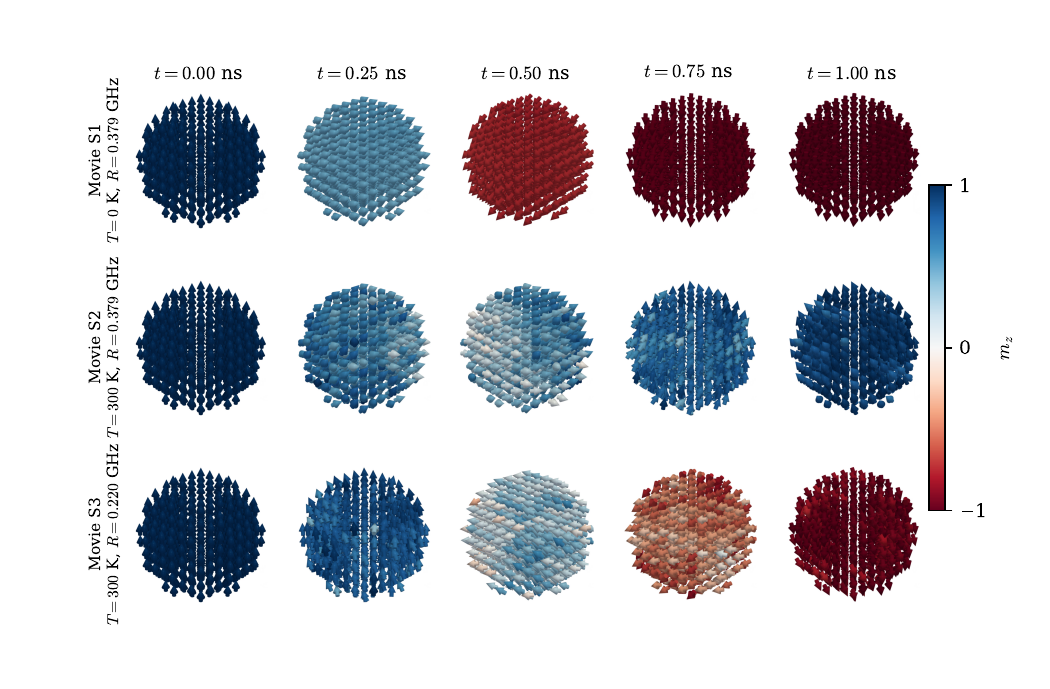}
\caption{Still frames from \movie{1}--\movie{3} (rows) at
$t=0$, 0.25, 0.50, 0.75 and \SI{1.00}{ns} (columns). Arrows show the local
magnetization direction in the \SI{20}{nm} sphere, coloured by $m_z$
(red: $-1$, blue: $+1$). Same camera and colour scale as the movies.}
\label{fig:snapshots}
\end{figure}

\section{Supplementary movies}
\label{sec:movies}

\noindent\textbf{\movie{1}} (\texttt{Movie\_S1.mp4}).
CCMP-driven magnetization reversal of a \SI{20}{nm} nanosphere at
$T=\SI{0}{K}$ with chirp parameter $R=\SI{0.379}{GHz}$
($\mu_0H_{\mathrm{mw}}=\SI{30}{mT}$, $f_0=\SI{21}{GHz}$; other parameters in
Table~\ref{tab:params}). The magnetization starts along $+\hat{\mathbf z}$
(blue) and precesses coherently with growing cone angle as the field
follows the chirp. The average $\langle m_z\rangle$ crosses zero at
$t\approx\SI{0.36}{ns}$ and falls below $-0.9$ at
$t\approx\SI{0.54}{ns}$; the particle then relaxes into the reversed state
$\langle m_z\rangle\approx-0.99$ (red). The reversal is nearly uniform
(macrospin-like) throughout. Arrows show the local magnetization, coloured
by $m_z$. Duration \SI{10.04}{s} (simulated time 0--\SI{1}{ns}).

\bigskip
\noindent\textbf{\movie{2}} (\texttt{Movie\_S2.mp4}).
Same as \movie{1} but at $T=\SI{300}{K}$ ($R=\SI{0.379}{GHz}$).
Thermal fluctuations make the magnetization non-uniform and the precession
loses phase with the fast chirp: $\langle m_z\rangle$ reaches a minimum of
$\approx0.25$ at $t\approx\SI{0.36}{ns}$ and then recovers towards the
initial state ($\langle m_z\rangle\approx+0.91$ at $t=\SI{1}{ns}$). Under
these conditions no switching occurs.

\bigskip
\noindent\textbf{\movie{3}} (\texttt{Movie\_S3.mp4}).
Same as \movie{2} ($T=\SI{300}{K}$) but with the slower chirp
$R=\SI{0.220}{GHz}$. The slower chirp keeps the field in step with the
precession for longer, and the magnetization reverses despite thermal
fluctuations: $\langle m_z\rangle$ crosses zero at
$t\approx\SI{0.64}{ns}$ and reaches $\approx-0.93$ at $t=\SI{1}{ns}$.

\section{Derivation of the energy change rate}
\label{sec:energy}

We start from the LLG equation used in the main text
[Eq.~\eqref{eq:llg}],
\begin{equation}
  \frac{d\mathbf{m}}{dt}
  = -\gamma\,\mathbf{m}\times\mathbf{H}_{\mathrm{eff}}
  + \alpha\,\mathbf{m}\times\frac{d\mathbf{m}}{dt},
  \label{sup:llg_gilbert}
\end{equation}
where $\mathbf{m}=\mathbf{M}/M_{\mathrm s}$, $\alpha$ is the Gilbert damping
constant and $\gamma$ the gyromagnetic ratio (with $\mathbf H_{\mathrm{eff}}$
in A/m, $\gamma$ includes the factor $\mu_0$). Solving
Eq.~\eqref{sup:llg_gilbert} for $d\mathbf m/dt$ gives
\begin{equation}
  \frac{d\mathbf{m}}{dt}
  = -\frac{\gamma}{1+\alpha^{2}}
    \left[\mathbf{m}\times\mathbf{H}_{\mathrm{eff}}
    + \alpha\,\mathbf{m}\times\left(\mathbf{m}\times\mathbf{H}_{\mathrm{eff}}\right)\right].
  \label{sup:llg}
\end{equation}

We write the magnetic energy density $\varepsilon$ in reduced form,
$E=\varepsilon/(\mu_0 M_{\mathrm s})$, so that
$\mathbf H_{\mathrm{eff}}=-\partial E/\partial\mathbf m$. The microwave
field enters only through the Zeeman term
$-\mathbf m\cdot\mathbf H_{\mathrm{mw}}(t)$, which depends explicitly on time.
Hence
\begin{equation}
  \frac{dE}{dt}
  = \frac{\partial E}{\partial\mathbf m}\cdot\frac{d\mathbf m}{dt}
  + \frac{\partial E}{\partial t}
  = -\mathbf H_{\mathrm{eff}}\cdot\frac{d\mathbf m}{dt}
  - \mathbf m\cdot\frac{d\mathbf H_{\mathrm{mw}}}{dt}.
  \label{sup:dEdt_general}
\end{equation}
Inserting Eq.~\eqref{sup:llg}, the precessional term drops out because
$\mathbf H_{\mathrm{eff}}\cdot(\mathbf m\times\mathbf H_{\mathrm{eff}})=0$,
and $\mathbf H_{\mathrm{eff}}\cdot[\mathbf m\times(\mathbf m\times\mathbf
H_{\mathrm{eff}})]=-|\mathbf m\times\mathbf H_{\mathrm{eff}}|^2$. For a
time-dependent microwave field the energy change rate is therefore
\begin{equation}
  \frac{dE}{dt}
  = -\frac{\alpha\gamma}{1+\alpha^2}
    \left|\mathbf{m}\times\mathbf{H}_{\mathrm{eff}}\right|^2
  - \mathbf{m}\cdot\frac{d\mathbf{H}_{\mathrm{mw}}}{dt}.
  \label{sup:dEdt}
\end{equation}
The first term is the (always non-positive) Gilbert dissipation; the second
is the power supplied or extracted by the microwave field.

The CCMP field of the main text [Eq.~\eqref{eq:ccmp}] is
\begin{equation}
  \mathbf{H}_{\mathrm{mw}}(t)
  = H_{\mathrm{mw}}\left[\cos\phi(t)\,\hat{\mathbf{i}}
  + \sin\phi(t)\,\hat{\mathbf{j}}\right],
  \qquad
  \phi(t) = 2\pi f_0\cos(2\pi R t)\,t,
  \label{sup:ccmp}
\end{equation}
whose phase has the time derivative
\begin{equation}
  \frac{d\phi(t)}{dt}
  = 2\pi f_0\left[\cos(2\pi R t) - (2\pi R)t\sin(2\pi R t)\right].
  \label{sup:dphi}
\end{equation}
Differentiating Eq.~\eqref{sup:ccmp} and using Eq.~\eqref{sup:dphi},
\begin{align}
  \frac{d\mathbf{H}_{\mathrm{mw}}}{dt}
  &= H_{\mathrm{mw}}\frac{d\phi(t)}{dt}
     \left[-\sin\phi(t)\,\hat{\mathbf{i}} + \cos\phi(t)\,\hat{\mathbf{j}}\right]
  \nonumber\\
  &= H_{\mathrm{mw}}\,2\pi f_0
     \left[\cos(2\pi Rt) - (2\pi R)t\sin(2\pi Rt)\right]
     \left[-\sin\phi(t)\,\hat{\mathbf{i}} + \cos\phi(t)\,\hat{\mathbf{j}}\right].
  \label{sup:dHdt}
\end{align}
Since $d\mathbf H_{\mathrm{mw}}/dt$ lies in the $xy$ plane, only the
in-plane magnetization components contribute. In the macrospin
approximation (uniform $\mathbf m$, consistent with the nearly uniform
reversal in \movie{1}) we write them in spherical coordinates,
\begin{equation}
  m_x = \sin\theta(t)\cos\phi_m(t),
  \qquad
  m_y = \sin\theta(t)\sin\phi_m(t),
  \label{sup:spherical}
\end{equation}
where $\theta$ is the polar angle from $+\hat{\mathbf z}$ and $\phi_m$ the
azimuthal angle of $\mathbf m$. The scalar product is
\begin{align}
  \mathbf{m}\cdot\frac{d\mathbf{H}_{\mathrm{mw}}}{dt}
  &= H_{\mathrm{mw}}\,2\pi f_0
     \left[\cos(2\pi Rt) - (2\pi R)t\sin(2\pi Rt)\right]
     \left[-m_x\sin\phi(t) + m_y\cos\phi(t)\right]
  \nonumber\\
  &= H_{\mathrm{mw}}\,2\pi f_0\sin\theta(t)
     \left[\cos(2\pi Rt) - (2\pi R)t\sin(2\pi Rt)\right]
  \nonumber\\
  &\quad\times\left[-\cos\phi_m(t)\sin\phi(t) + \sin\phi_m(t)\cos\phi(t)\right].
  \label{sup:mdotdH}
\end{align}
With the identity
$-\cos\phi_m\sin\phi + \sin\phi_m\cos\phi = \sin(\phi_m-\phi)$ and the phase
difference between the magnetization and the microwave field
\begin{equation}
  \Phi(t) = \phi_m(t) - \phi(t),
  \label{sup:Phi}
\end{equation}
the microwave-induced contribution becomes
\begin{equation}
  \left(\frac{dE}{dt}\right)_{\mathrm{mw}}
  = -H_{\mathrm{mw}}\,2\pi f_0\sin\theta(t)\sin\Phi(t)
     \left[\cos(2\pi Rt) - (2\pi R)t\sin(2\pi Rt)\right].
  \label{sup:dEdt_mw}
\end{equation}
Substituting Eq.~\eqref{sup:dEdt_mw} into Eq.~\eqref{sup:dEdt}, the complete
energy change rate is
\begin{equation}
  \boxed{
  \begin{aligned}
  \frac{dE}{dt}
  = {}&-\frac{\alpha\gamma}{1+\alpha^2}
     \left|\mathbf{m}\times\mathbf{H}_{\mathrm{eff}}\right|^2\\
   &- H_{\mathrm{mw}}\,2\pi f_0\sin\theta(t)\sin\Phi(t)
     \left[\cos(2\pi Rt) - (2\pi R)t\sin(2\pi Rt)\right]
  \end{aligned}
  }
  \label{sup:dEdt_final}
\end{equation}
The microwave term is largest in magnitude when $\Phi=\pm\pi/2$, i.e.\ when
the in-plane magnetization is a quarter period out of phase with the field,
and its sign depends on both $\sin\Phi$ and the sign of $d\phi/dt$, which
reverses as the chirp passes through zero frequency.